# Dynamic Optical Stability in Two-Photon Ophthalmoscopy for Human In vivo Retinal Imaging using Common Alignment Factor Framework

Atul Kumar Dubey*[a,c], Raphael Francis L. Aguas,[a,b,c], and Andrew W. Browne*[a,b,c]

[a] Brunson Center for Translational Vision Research, Department of Ophthalmology and Vision Science, University of California, Irvine

[b] Department of Biomedical Engineering, University of California Irvine

[c] Gavin Herbert Eye Institute, Department of Ophthalmology and Vision Science, University of California Irvine

850 Health Sciences Rd, Irvine, CA 92617, United States

*Corresponding authors: Atul Kumar Dubey (atulkumd@hs.uci.edu) and Andrew W. Browne (abrowne1@hs.uci.edu)

**Abstract:** In vivo human two-photon retinal imaging is fundamentally constrained by dynamic optical instability, where involuntary ocular motion disrupts the focal confinement required for efficient nonlinear excitation. We introduce the Common Alignment Factor (CAF), a physics-based framework that quantifies frame-by-frame optical stability during retinal imaging. CAF references the two-photon excited fluorescence signal to the simultaneously acquired reflectance signal and normalizes it by the effective excitation density that remains after motion-dependent loss of focal confinement, providing a frame-by-frame indicator associated with beam-to–eye alignment. Implemented in real time, CAF continuously estimates the achievable Area of Scanning to optimize refractive lens position and maintain excitation beam alignment with the eye’s optical axis. Experimental validation in human subjects demonstrates improved fluorescence reliability, enhanced excitation stability, and preservation of imaged retinal structure while reducing motion-induced variability. CAF confines reliable optical tolerance and establishes a basis for quantitative in vivo structural two-photon human retinal imaging.

***GitHub Link:*** *https://github.com/atuldubey1200/CAF-Retinal-Imaging*

## Main

Two-photon ophthalmoscopy **(2PO)** is an advanced near-infrared **(NIR)** nonlinear imaging technique that enables in-vivo retinal visualization and optical access to endogenous fluorophores. It extends spectral access beyond conventional single-photon excitation in the visible spectral range, expanding the scope for noninvasive retinal diagnostics[1,2,3]. Using a femtosecond-pulsed NIR laser, 2PO induces two-photon absorption, in which two lower-energy NIR photons are absorbed at the retina simultaneously to excite fluorophores with energy equivalent to a single ultraviolet photon at half the excitation wavelength [4,5]. This nonlinear mechanism permits noninvasive imaging of intrinsically UV-excitable retinal fluorophores under ocular-safe conditions, providing a unique opportunity to investigate retinal biochemistry in the living human eye[6,7]. Critically, 2PO expands optical access to photoreceptors and the retinal pigment epithelium **(RPE)**, where retinoid recycling generates bisretinoid byproducts that serve as established retinal health biomarkers[10–12], enabling direct interrogation of upstream UV-absorbing retinoid precursors and early bisretinoid chemistry that remain inaccessible to conventional fundus autofluorescence based on visible-light excitation [13–16].

Despite these advantages, quantitative in-vivo 2PO is fundamentally limited by dynamic optical instability[17,18] because efficient two-photon excited fluorescence **(2PEF)** requires the excitation beam to remain tightly confined to the focal volume, making nonlinear excitation highly sensitive to small alignment errors[19,20]. Involuntary eye motion, pupil decentration, uncorrected ocular aberrations, and subject movement continuously perturb the excitation geometry, altering the effective excitation density **(EED)** delivered to the retina[21], reducing fluorescence, degrading structural fidelity[22], and compromising quantitative reliability[23]. Adaptive optics corrects time-varying wavefront aberrations[17] within the corrected pupil aperture but does not itself maintain beam–pupil registration or axial focus[20]. To address this limitation, We introduce the **Common Alignment Factor (CAF)**, a physics-based optical stability framework that integrates the reflectance-referenced 2PEF response, motion-dependent excitation confinement, and EED to quantify effective nonlinear excitation and, through real-time Area of Scanning **(AOS)** computation, optimize refractive lens position and maintain optical alignment for reliable structural retinal imaging, providing a foundation for future assessment of localized disease-associated functional changes.

Dynamic optical instability was observed and investigated with our custom **2PO** system **(Fig. 1A)**. Retinal imaging used a mode-locked femtosecond laser (770 nm, 75 fs, 5.6 MHz, 300 µW) enabling simultaneous NIR reflectance and 2PEF imaging. **Fig.1B** shows laser spectra and beam profiles at the source and eye, with beam expansion from 2.5 to 3.0–3.5 mm at the cornea to accommodate subject-specific optical variability while preserving spectral content and ocular safety[24–26]. Simultaneous SLO reflectance and 2PEF images were acquired with the STAR protocol[26] in maximum four synchronized 30-frame runs (~120 registered image pairs).

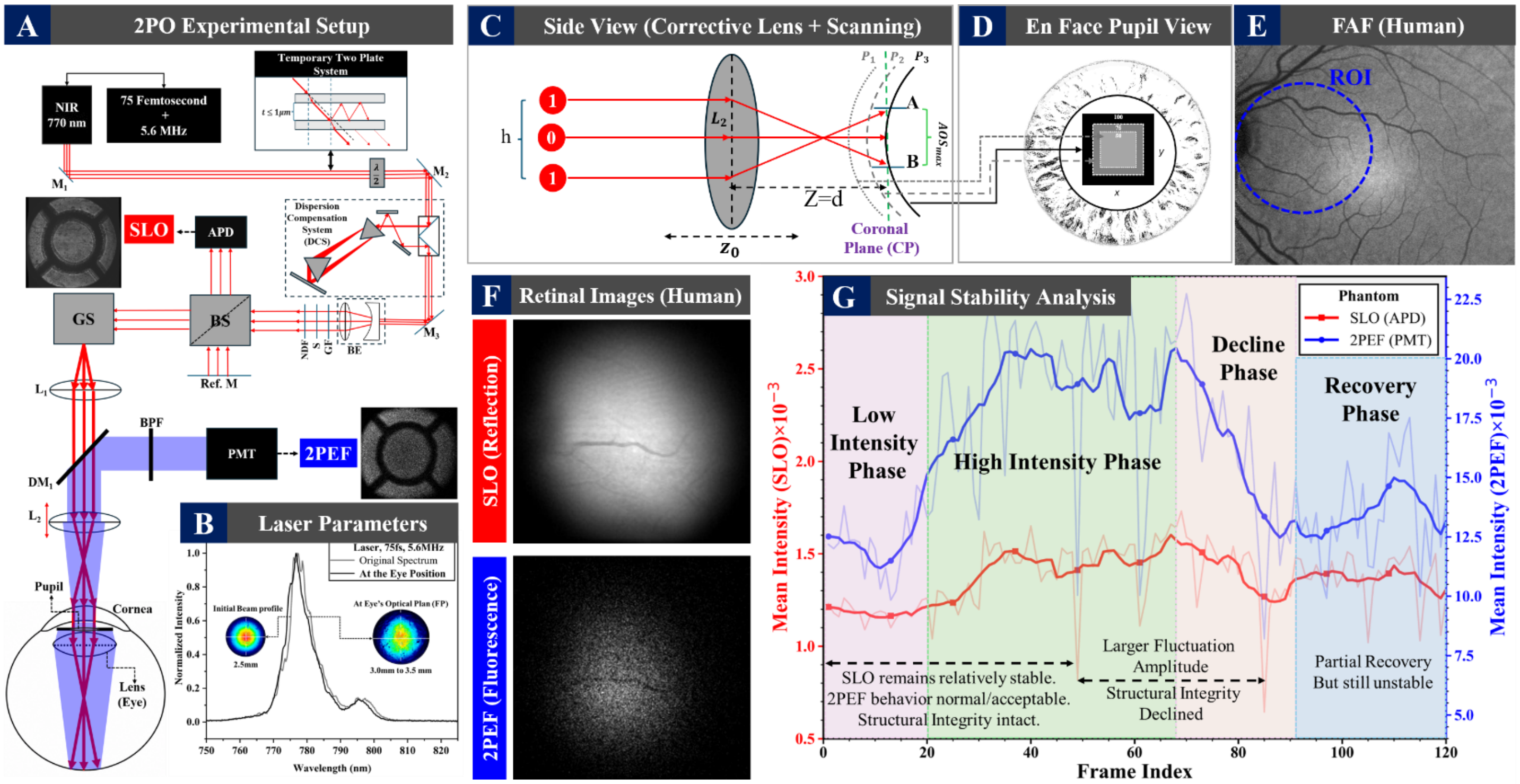

***Fig. 1.*** *2PO system and phantom-based alignment validation.* ***A*** *Schematic of the 2PO system using a 770 nm, 75 fs, 5.6 MHz laser and dual detection for SLO (APD) and 2PEF (PMT). Phantom images adjacent to the corresponding detectors illustrate stable optical alignment under stationary-sample conditions.* ***B*** *Laser spectra at output and eye plane with beam profile expansion from 2.5 mm to 3.0–3.5 mm. 2PO signal behavior in human subject.* ***C*** *Side view showing axial translation of corrective lens $L_2$ to accommodate subject-specific refractive error and optimize beam–eye alignment.* ***D*** *En face pupil view showing the scanning-beam footprint accommodated within the pupil aperture.* ***E*** *Human fundus autofluorescence (FAF) image indicating the selected retinal region of interest (ROI).* ***F*** *Simultaneously acquired human subject SLO reflectance and 2PEF images.* ***G*** *Frame-by-frame Temporal fluctuation analysis of subject showing low-intensity, high-intensity, decline, and recovery phases, with enhanced fluctuation sensitivity observed on the 2PEF channel.*

The collimated scanning beam spans a height $h$ before $L_2$, with symmetric upper and lower paths (1) about the principal axis (0) **(Fig. 1C)**. Axial translation of $L_2$ accommodates subject-specific refractive error and adjusts the scanning-beam footprint at the pupil; the retinal area subtended by the transmitted scan defines the Area of Scanning **(AOS)** accessible for nonlinear excitation. The corresponding en face view illustrates pupil-plane beam coverage, with pupil size and beam entry position constraining the accessible retinal field (**Fig. 1D**). The fundus autofluorescence (FAF) image provides an anatomical reference for retinal targeting, with the overlaid blue circle delineating the region of interest (ROI) selected for 2PEF acquisition (**Fig. 1E**).

Simultaneously acquired, spatially registered 120-frame SLO and 2PEF sequences from human subjects are shown in **Fig. 1F**. The corresponding mean intensity of SLO and 2PEF traces in **Fig. 1G** demonstrate that, under fixed imaging parameters physiological eye motion is associated with dynamic changes in beam–retina alignment and signal stability. Relative to reflectance, nonlinear fluorescence exhibits substantially greater temporal variability. This exemplar dataset was selected as the reference measurement because it captures the full range of optical alignment states encountered during *in vivo* imaging. Initially, the system operates in a low-intensity regime, reflecting stable but suboptimal beam–retina coupling with minimal frame-to-frame variability. As optical overlap improves, the system enters a high-intensity phase where excitation efficiency reaches its maximum. Near this optimum, small involuntary eye movements produce larger frame-to-frame fluctuations because nonlinear excitation becomes highly sensitive to microscopic alignment perturbations. Continued motion shifts the system away from the optimum, producing a decline phase with reduced signal intensity, increased temporal fluctuations, and progressive loss of retinal structural integrity. Partial restoration of beam–retina overlap produces a recovery phase in which fluorescence only partially recovers while temporal instability persists. These observations demonstrate that *in vivo* retinal imaging is a dynamic optical process under the fixed laser, scan and detector settings that traverses distinct alignment regimes governing excitation efficiency, image quality, and fluorescence stability.

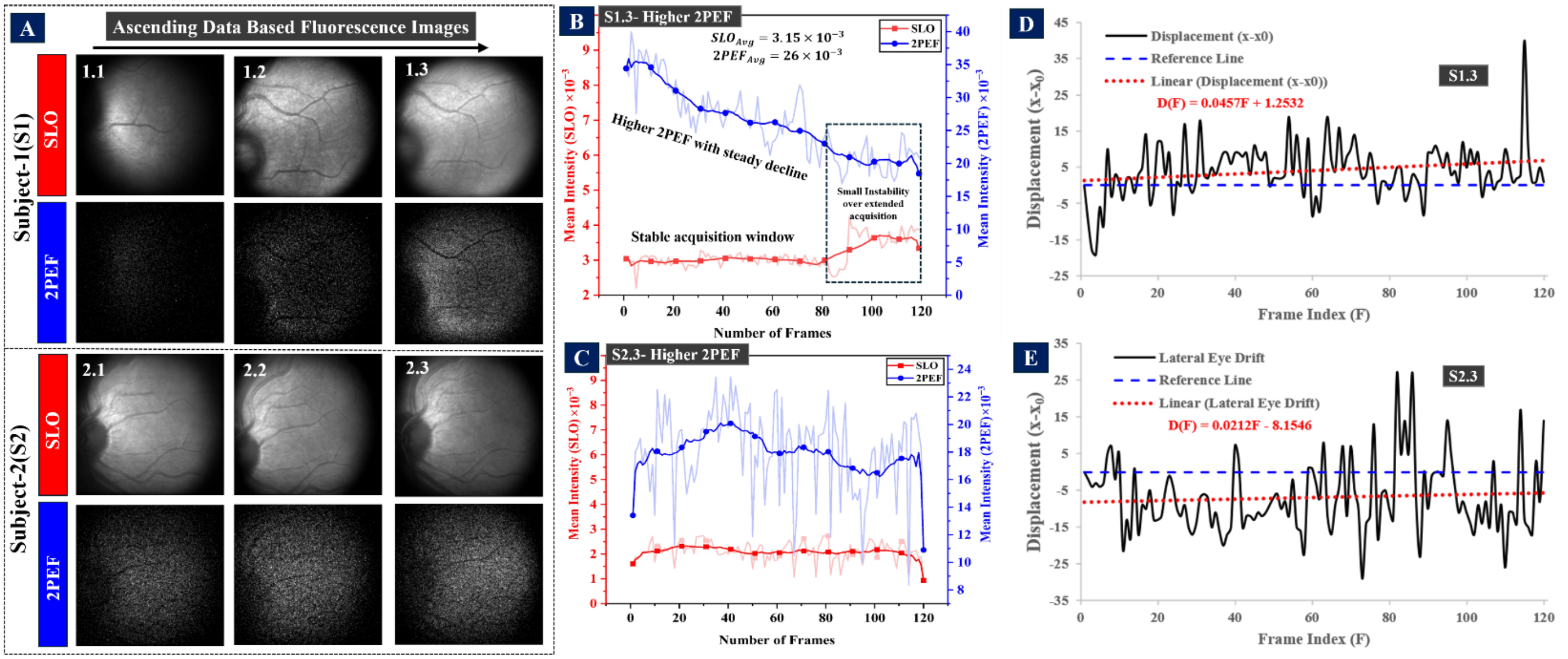

***Fig.2 Progressive improvement in human retinal 2PEF imaging.*** ***A*** *Representative SLO and 2PEF images arranged in ascending fluorescence intensity.* ***B,C*** *Temporal evolution of SLO and 2PEF signals for the highest-quality acquisitions of Subjects 1 and 2.* ***D,E*** *Cumulative lateral eye drift relative to the first raw SLO frame. All measurements shown were acquired with manual optical alignment.*

The subsequent human imaging used refined subject positioning to improve beam–eye coupling from alignment issues found in **Fig.1** across the sequential segments of the reference acquisition. **Fig. 2A** shows selected registered SLO reflectance and 2PEF images from two subjects (S1 and S2), arranged in ascending mean fluorescence intensity to illustrate progressive fluorescence enhancement. Acquisitions with poorer alignment are not included in the displayed image series in **Fig. 2A**. **Fig. 2B–2C** presents the highest-quality acquisitions (S1.3 and S2.3). Both acquisitions exhibit sustained 2PEF signals, but temporal fluctuations persist, consistent with changes in beam–retina coupling. Subject 1 maintains a longer stable imaging window with smaller frame-to-frame fluctuations, preserving visible retinal structure despite gradually declining fluorescence, whereas Subject 2 exhibits larger fluctuations, a shorter stable period, and greater structural degradation. These differences are consistent with lateral displacement relative to the first raw SLO frame, $\mathbf{D(F) = x(F) - x_0}$, measured from the raw SLO sequences **(Fig. 2D–2E)**, where $x(F)$ is the lateral position at frame F and $x_0$ is the initial reference position. Subject 1 exhibits a larger average drift rate (0.0457 pixels/frame), but gradual displacement preserves beam–retina coupling; Subject 2 exhibits a smaller rate (0.0212 pixels/frame) but substantially larger frame-to-frame deviations, suggesting that the rate of displacement alone does not explain the observed signal variability. These examples motivate assessment of optical alignment alongside fluorescence intensity.

Establishing this initial alignment provides a basis for frame-by-frame characterization of residual signal variability and its relationship to physiological eye motion. An optical alignment framework was therefore developed from more than 100 registered measurements acquired over a period of months from seven human subjects, spanning diverse optical alignment conditions, fluorescence responses, and motion characteristics during *in vivo* retinal imaging **(Fig. 3A)**. Each registration was assigned a sequential index along the x-axis, with one index per registration. The framework exploits the shared retinal excitation of simultaneously acquired SLO reflectance (linear) and 2PEF (quadratic) signals construct a reflectance-referenced nonlinear response[27].

$$I_{\mathrm{SLO}}(r) = \kappa R(r) I(r) \tag{1}$$

where $R(r)$is the retinal reflectance and $\kappa$ is the reflectance-channel collection constant. In contrast, the 2PEF signal follows the quadratic excitation dependence[27],

$$I_{\mathrm{2PEF}}(r) = \eta \delta C(r) I^2(r) \tag{2}$$

where $C(r)$ is the local fluorophore concentration, $\delta$ is the two-photon absorption cross-section, and $\eta$ is the fluorescence-detection efficiency. Assuming both channels sample the same local excitation intensity $I(r)$, dividing fluorescence by squared reflectance cancels $I^2(r)$ while retaining fluorophore, reflectance, and channel-efficiency factors:

$$A(r) = \frac{I_{\mathrm{2PEF}}(r)}{I_{\mathrm{SLO}}^2(r)} = \frac{\eta \delta C(r)}{\kappa^2 R^2(r)} \tag{3}$$

The logarithmic response, $\log_{10}[A(r)]$, is summarized in **Fig. 3B**. The value of $\log_{10}[A(r)] = 0$ corresponds to the reference optical alignment state $(A = 1)$, where the normalized two-photon response reaches the ideal excitation condition. Values of $\log_{10}[A(r)] < 0$ indicate progressive degradation of beam–retina optical coupling, leading to reduced excitation confinement and diminished fluorescence generation, whereas $\log_{10}[A(r)] > 0$ represents excitation exceeding the normalized reference state.

While $A(r)$ characterizes the normalized nonlinear excitation at the local retinal position, it does not account for the spatial extent over which sufficient excitation is maintained. To quantify the fraction of the scanned retinal area supporting effective two-photon excitation, the excitation-confinement parameter was derived from the relative SLO and 2PEF spatial profiles shown in **Fig. 3C**, calculated from the representative reference measurement presented in **Fig. 1G**. The SLO profile represents the total scanned retinal area, whereas the narrower 2PEF profile defines the region in which sufficient photon density is maintained for two-photon excitation. Their relationship defines the excitation-confinement parameter (derived in method section),

$$C_{\mathrm{AOS}} = \sqrt{\left(\frac{\mathrm{FWHM}_{\mathrm{2PEF}}}{\mathrm{FWHM}_{\mathrm{SLO}}}\right)\left(\frac{A_{\mathrm{2PEF}}}{A_{\mathrm{SLO}}}\right)} \tag{4}$$

where $\mathrm{FWHM}_{2PEF}$ and $\mathrm{FWHM}_{SLO}$ denote the excitation widths of the fluorescence and reflectance profiles, respectively, and $A_{2PEF}$ and $A_{SLO}$ represent their corresponding enclosed areas. The excitation-confinement parameter combines the relative excitation width and effective retinal area into a normalized volumetric measure of the retinal region supporting nonlinear excitation. $C_{\mathrm{AOS}}$ approaches unity when excitation remains confined within the accessible retinal area and decreases as motion broadens the excitation distribution. The same analysis protocol was subsequently applied to all registered measurements. To quantify motion-dependent changes relative to the stable optical state, the excitation-confinement parameter is normalized as

$$C_N(M) = \frac{C_{\mathrm{AOS}}(M)}{C_{\mathrm{AOS}}^{\mathrm{stable}}} \tag{5}$$

The experimental $C_N(M)$ values were well described by the empirical response function shown in **Fig. 3(D),**

$$C_N(M) = \frac{2M\alpha_f}{\sigma_M^2} \exp\left(-\frac{M^2}{\sigma_M^2}\right) \tag{6}$$

where $\alpha_f$ represents the normalized fluorescence-fluctuation amplitude and $\sigma_M$ describes the spread of retinal motion. Integration gives the cumulative response function shown in Fig. 3(E),

$$f(M) = \int C_N(M)\, dM = 1 - \alpha_f \exp\left(-\frac{M^2}{\sigma_M^2}\right) \tag{7}$$

Here, $C_N(M)$ describes excitation confinement distribution at a specific motion state, whereas $f(M)$ represents the cumulative excitation-confinement distribution function, an integrated model response as motion increases. The minimum, median, and maximum parameter sets in **Fig. 3E** define the experimentally observed range from stable to degraded excitation confinement. $f(M)$ provides an empirical weighting term for EED available for nonlinear excitation.

The optical interpretation of the framework is illustrated in **Fig.3F**. Subject motion can shift the beam away from the optimal retinal position, broadens the excitation profile over the scanning area, and lowers the local photon density. The incident optical power $P_{\mathrm{ex}}$ remains fixed, but the corresponding excitation density is

$$\rho_{\mathrm{ex}} = \frac{P_{\mathrm{ex}}}{AOS} \tag{8}$$

Here, $P_{\mathrm{ex}}$ is normalized to its on-axis maximum, and the normalized scanning area is defined as $\mathrm{AOS} = \mathrm{A}_{\mathrm{2PEF}}/\mathrm{A}_{\mathrm{SLO}}$, **Fig.3C**. Because two-photon excitation depends quadratically on photon density, the motion-dependent EED is therefore

$$EED(M) = \rho_{\mathrm{ex}}^2 f(M) = \left(\frac{P_{\mathrm{ex}}}{AOS}\right)^2 f(M) \tag{9}$$

**Fig.3F.1** shows the frame-by-frame $EED$ calculated for the minimum, median, and maximum motion-fluctuation conditions. Lower $\alpha_f$ and $\sigma_M$ preserve a larger effective excitation density, whereas increased fluorescence fluctuation and motion spread reduce the nonlinear excitation available at the retina.

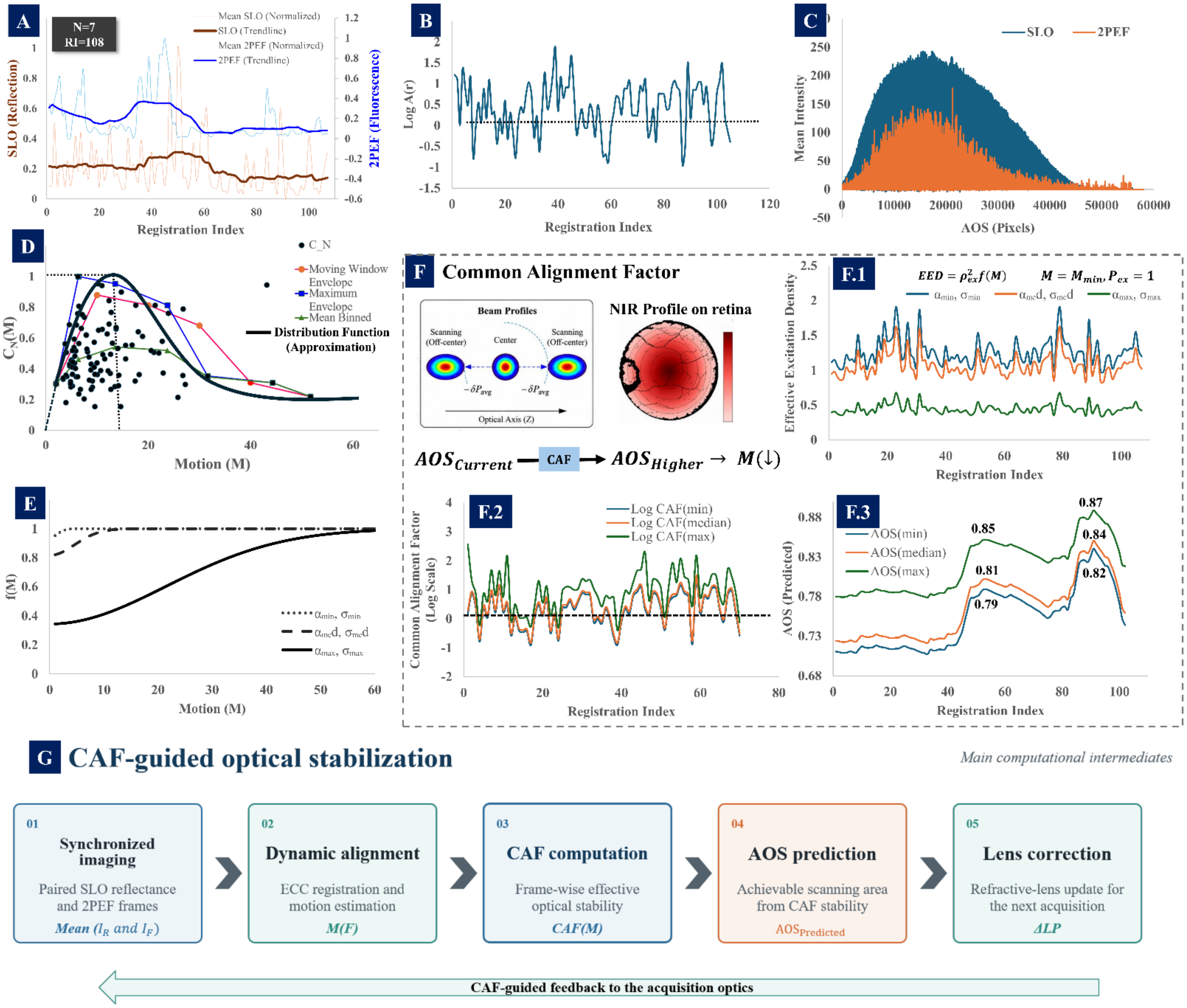

***Fig. 3*** *Mathematical development of the Common Alignment Factor (CAF) framework.* ***A*** *Experimental dataset from 108 registered measurements acquired from seven human subjects.* ***B*** *Logarithmic reflectance-referenced two-photon response and alignment deviation.* ***C*** *Excitation-confinement parameter (*$C_{AOS}$*) derived from the relative SLO and 2PEF excitation profiles.* ***D*** *Motion-dependent normalized excitation-confinement distribution,* $C_N(M)$*.* ***E*** *Cumulative excitation-confinement function,* $f(M)$*.* ***F*** *Common Alignment Factor framework.* ***F.1*** *Motion-dependent effective excitation density (EED).* ***F.2*** *Frame-by-frame logarithmic Common Alignment Factor (CAF).* ***F.3*** *CAF-based prediction of the achievable scanning area (AOS).* ***G*** *Overview of the computational framework for processing, registration, CAF analysis, and quantitative output generation from human retinal two-photon imaging.*

Although $EED(M)$ describes the motion-dependent excitation available over the scanning area, it does not account for rapid frame-to-frame optical fluctuations arising from fixation jitter, microsaccades, beam wandering, and residual optical coupling. These local perturbations reduce the usable nonlinear excitation and are quantified from the normalized SLO reflectance as

$$g(M_i) = \frac{\left[I_{R,\text{norm}}(i) - \bar{I}_{R,\text{norm}}\right]^2}{\bar{I}_{R,\text{norm}}^{\,2}} \tag{10}$$

where $I_{R,\text{norm}}(i)$ is the normalized SLO reflectance intensity of the $i^{\text{th}}$ frame and $\bar{I}_{R,\text{norm}}$ is the mean normalized SLO reflectance intensity over the analyzed image sequence. The usable effective excitation becomes,

$$E_{\text{eff}}(M) = \rho_{\text{ex}}^{2} f(M) - g(M) \tag{11}$$

The reflectance-referenced nonlinear response $A(M)$ contains both intrinsic beam–eye coupling and the predictable excitation changes arising from motion-dependent excitation redistribution. Normalizing $A(M)$ by the effective excitation $E_{\text{eff}}(M)$ removes these predictable excitation-dependent variations, yielding the **Common Alignment Factor (CAF)**,

$$\boldsymbol{CAF(M)} = \frac{\boldsymbol{A(M)}}{\boldsymbol{E}_{\textbf{eff}}\boldsymbol{(M)}} = \frac{\boldsymbol{I_F(M)/I_R^2(M)}}{\boldsymbol{\rho}_{\textbf{ex}}^{\boldsymbol{2}}\boldsymbol{f(M)-g(M)}} \tag{12}$$

CAF therefore compensates for excitation-density redistribution, motion-dependent confinement, and local reflectance fluctuations, leaving a normalized frame-by-frame indicator associated with optical alignment. **Fig. 3F.2** presents the resulting logarithmic CAF for the minimum, median, and maximum motion conditions.

Because reliable nonlinear imaging requires both strong alignment and low temporal variability, the CAF sequence is summarized by the stability index

$$S = \frac{\text{mean}(CAF)}{\text{std}(CAF)} \tag{13}$$

A larger $S$ indicates lower temporal variability relative to the mean CAF. Because optical stability determines the fraction of the retinal area capable of sustaining nonlinear excitation, the stability index can be mapped to the physically accessible scanning area.

$$AOS_{\text{min}} \leq AOS_{\text{predicted}} \leq AOS_{\text{max}}$$

The stability index is therefore mapped to this range using

$$\boldsymbol{AOS}_{\textbf{predicted}} = \textbf{min}\left[\boldsymbol{AOS}_{\textbf{max}},\ \textbf{max}\left(\boldsymbol{AOS}_{\textbf{min}},\ \boldsymbol{AOS}_{\textbf{max}}\frac{\boldsymbol{s}}{\boldsymbol{s+1}}\right)\right] \tag{14}$$

As shown in **Fig. 3F.3**, the predicted AOS follows the temporal CAF behavior while remaining within the experimentally defined optical limits. Under the measured human imaging conditions, the predicted AOS ranged from approximately **70% to 87%**, representing the retinal area capable of sustaining stable nonlinear excitation. Thus, CAF converts simultaneous SLO reflectance and 2PEF fluorescence measurements into a frame-resolved measure of intrinsic optical alignment and a physically bounded prediction of the retinal area supporting efficient two-photon excitation.

To experimentally validate the proposed framework, CAF was implemented as a real-time optical alignment system for *in-vivo* retinal 2PO **(Fig.3G).** Simultaneously acquired SLO reflectance and 2PEF fluorescence images were processed to compute CAF, predict the achievable AOS, and generate adaptive refractive-lens corrections for maintaining optimal beam–eye–retina coupling. Final image reconstruction was performed offline using a hierarchical registration pipeline[7].

## Results

**Fig. 4A** presents representative simultaneously acquired SLO reflectance and 2PEF fluorescence images from Subject 1 following CAF-guided optical alignment and subsequent offline hierarchical registration (IMF, DFT phase-correlation, ECC affine, and deformable registration), with the corresponding temporal intensity profiles shown in **Fig. 4B**. Stable fluorescence was maintained throughout the imaging session despite physiological eye motion, indicating preservation of nonlinear excitation under adaptive optical alignment. During imaging, frame-by-frame image rotation and scale estimated by real-time ECC registration **(Fig. 4C)** were incorporated into the CAF framework to quantify optical alignment. Combined with the simultaneously acquired SLO reflectance and 2PEF fluorescence signals, these measurements enabled frame-wise CAF computation and continuous adaptive refractive-lens correction. The modeled cumulative response, (f(M) **(Fig. 4D),** exhibited transient departures from unity during acquisition, while its trend line remained stable and close to unity throughout, indicating limited drift in the model-derived response despite short-term fluctuations. In contrast, the local fluctuation term, $g(M)$ **(Fig. 4E),** isolated rapid perturbations arising from fixation jitter, microsaccades, beam wandering, and residual optical coupling. Together, these complementary metrics enabled continuous estimation of optical alignment during imaging. During CAF-guided correction, the mean CAF progressively increased while the normalized Stability Index varied over the acquisition **(Fig. 4F)**. Consequently, the CAF-predicted AOS closely followed the experimentally measured AOS while remaining within the theoretical operating range throughout the acquisition **(Fig. 4G)**.

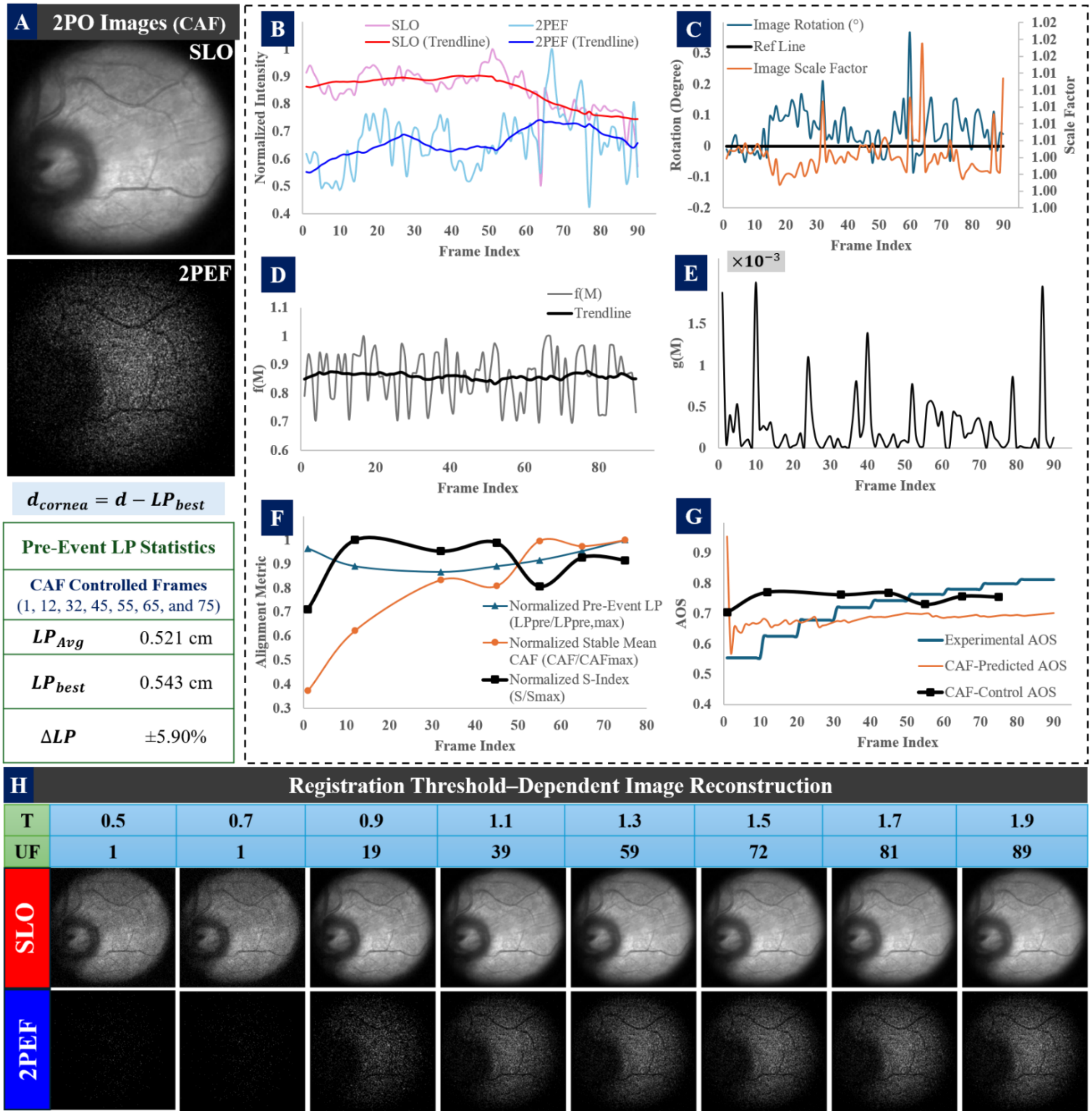

***Fig. 4 Experimental validation of the Common Alignment Factor (CAF) framework during in vivo human retinal imaging. A*** *Representative CAF-guided SLO reflectance and 2PEF images.* ***B*** *Corresponding temporal intensity profiles.* ***(C)*** *Frame-by-frame image rotation and scale estimated by ECC registration for optical alignment analysis.* ***D–E*** *Motion-dependent excitation-confinement and local fluctuation metrics derived from the proposed framework.* ***F*** *Evolution of the normalized refractive-lens position, mean CAF, and stability index during adaptive alignment.* ***G*** *Comparison of the experimentally measured, CAF-predicted, and CAF-controlled Area of Scanning (AOS).* ***H*** *Threshold-dependent image reconstruction showing progressive recovery of retinal structural information. The inset table summarizes the refractive-lens statistics for the CAF-controlled frames.*

**Fig. 4H** compares reconstructions obtained at different registration thresholds (T), with the number of frames used (UF) shown for each reconstruction. This comparison illustrates how frame-selection criteria influence the final image, providing a practical basis for selecting a threshold that balances frame retention with preservation of visible retinal detail. Differences in image appearance can reflect both the selected frames and the number of frames averaged. The accompanying table summarizes the refractive-lens statistics for the CAF-controlled frames, showing convergence to a mean lens position of $LP_{\text{avg}} = 0.521\text{cm}$ and an optimal position of $LP_{\text{best}} = 0.543\text{cm}$, corresponding to only ±5.90% variation. Together, these results demonstrate that CAF maintained optimal beam–eye–retina alignment while preserving stable nonlinear excitation and high-quality retinal image reconstruction.

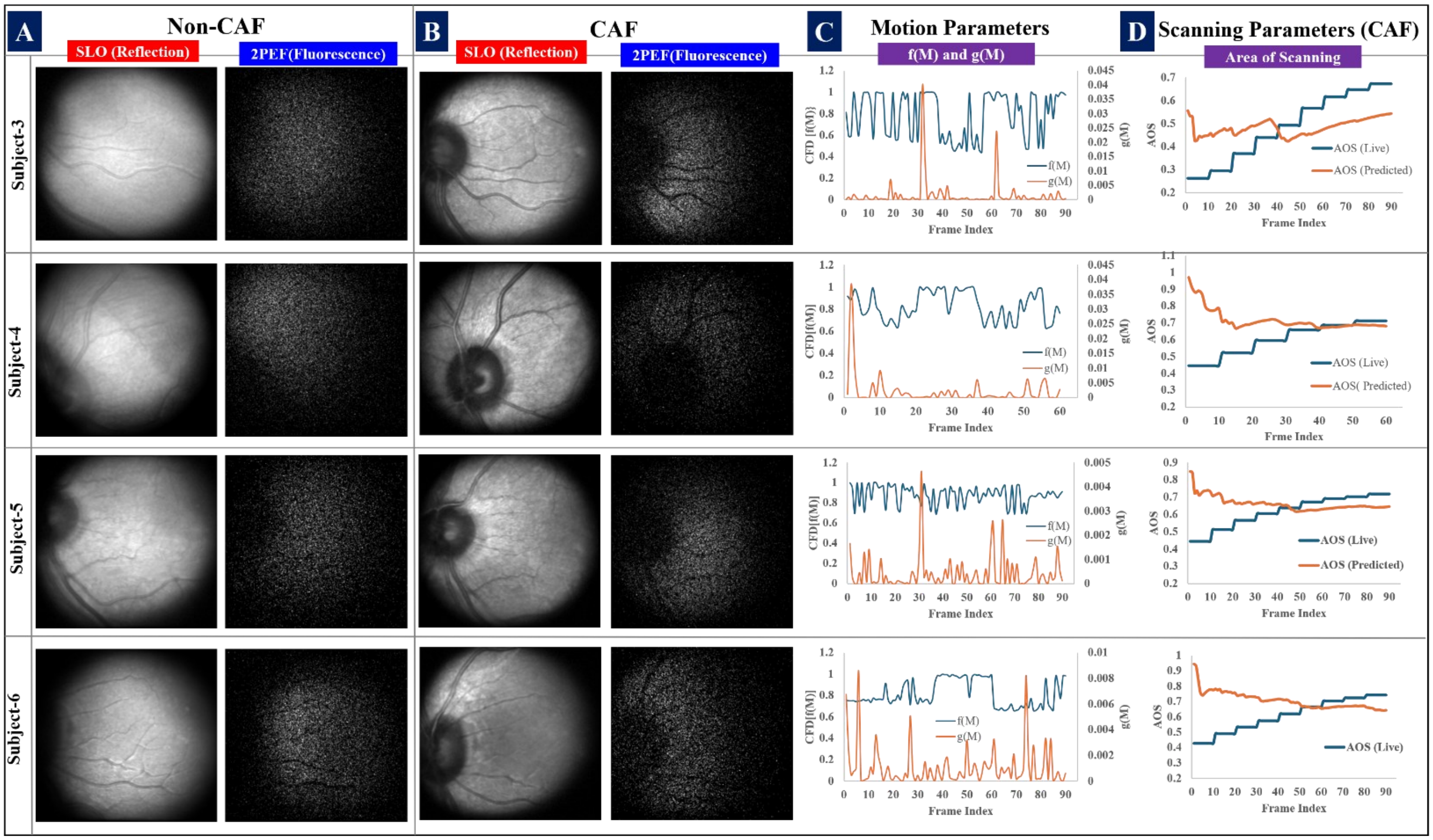

***Fig. 5 Multisubject evaluation of the CAF framework during human retinal imaging.*** *Representative SLO reflectance and 2PEF fluorescence images acquired under* ***A*** *Non-CAF and* ***B*** *CAF conditions for Subjects 3–6, with each row corresponding to one subject. The image comparisons illustrate subject-dependent changes in retinal structural visibility following CAF-guided optical alignment.* ***C*** *Temporal profiles of the motion parameters (f(M)) (blue, left axis) and (g(M)) (orange, right axis).* ***D*** *AOS (Live) (blue) and CAF-predicted AOS (orange)plotted against frame index during the corresponding CAF acquisitions.*

**Fig.5** illustrates application of the proposed CAF framework across four challenging human retinal imaging sessions because these subjects produced detectable two-photon fluorescence but limited retinal structural information in the initial acquisitions. In the initial non-CAF acquisitions as shown in **Fig.5(A)**, Subject 6 showed partially resolved retinal structure, whereas Subjects 3–5 consistently produced weak or poorly resolved retinal structures because stable nonlinear excitation could not be maintained. Following CAF-guided optical alignment, all four subjects demonstrated improved retinal structural preservation in the registered 2PEF images **(Fig. 5B).** Although the degree of recovery remained subject dependent, recognizable retinal features became consistently visible across all subjects. Subject 3 exhibited the greatest structural recovery, whereas Subjects 4–6 recovered substantially more retinal information despite larger physiological optical fluctuations.

The corresponding motion parameters, $f(M)$and $g(M)$, are presented in **Fig. 5C**. Across all subjects, the $f(M)$ trendline remained close to unity, indicating that most nonlinear excitation was preserved throughout imaging, whereas $g(M)$isolated rapid. Despite substantial inter-subject differences in detector responses and motion characteristics, the CAF-predicted Area of Scanning (AOS) in **Fig.5D** closely followed the experimentally measured AOS throughout each imaging session, demonstrating robust adaptation to subject-specific optical variability while accurately estimating the retinal area capable of sustaining nonlinear excitation.

Together, these findings suggest that CAF could help preserve retinal detail during future 2PO imaging of patients with age-related macular degeneration or Stargardt disease. This may be particularly relevant for older patients or those imaged before or after surgery, when difficulty maintaining stable fixation and fluctuations in optical alignment compromise image quality. If validated in patient cohorts, more consistent 2PEF images could support assessment of affected retinal regions and monitoring of changes during treatment.

## Discussion

The present study examines dynamic optical alignment as a factor affecting quantitative in vivo retinal two-photon imaging. Rather than treating physiological eye motion solely as a post hoc registration issue, the proposed CAF establishes relationships between physiological eye motion and changes in nonlinear excitation using descriptors of excitation confinement, effective excitation density, and beam–eye optical coupling. As illustrated in **Fig. 6A**, CAF-guided imaging preserves optical confinement close to the reference condition, limiting excitation broadening and maintaining retinal structural fidelity, while **Inset 6A** shows the corresponding narrowing of the displayed normalized Gaussian profile. These profiles are distinguished from direct measurements of the retinal excitation point spread function (PSF).

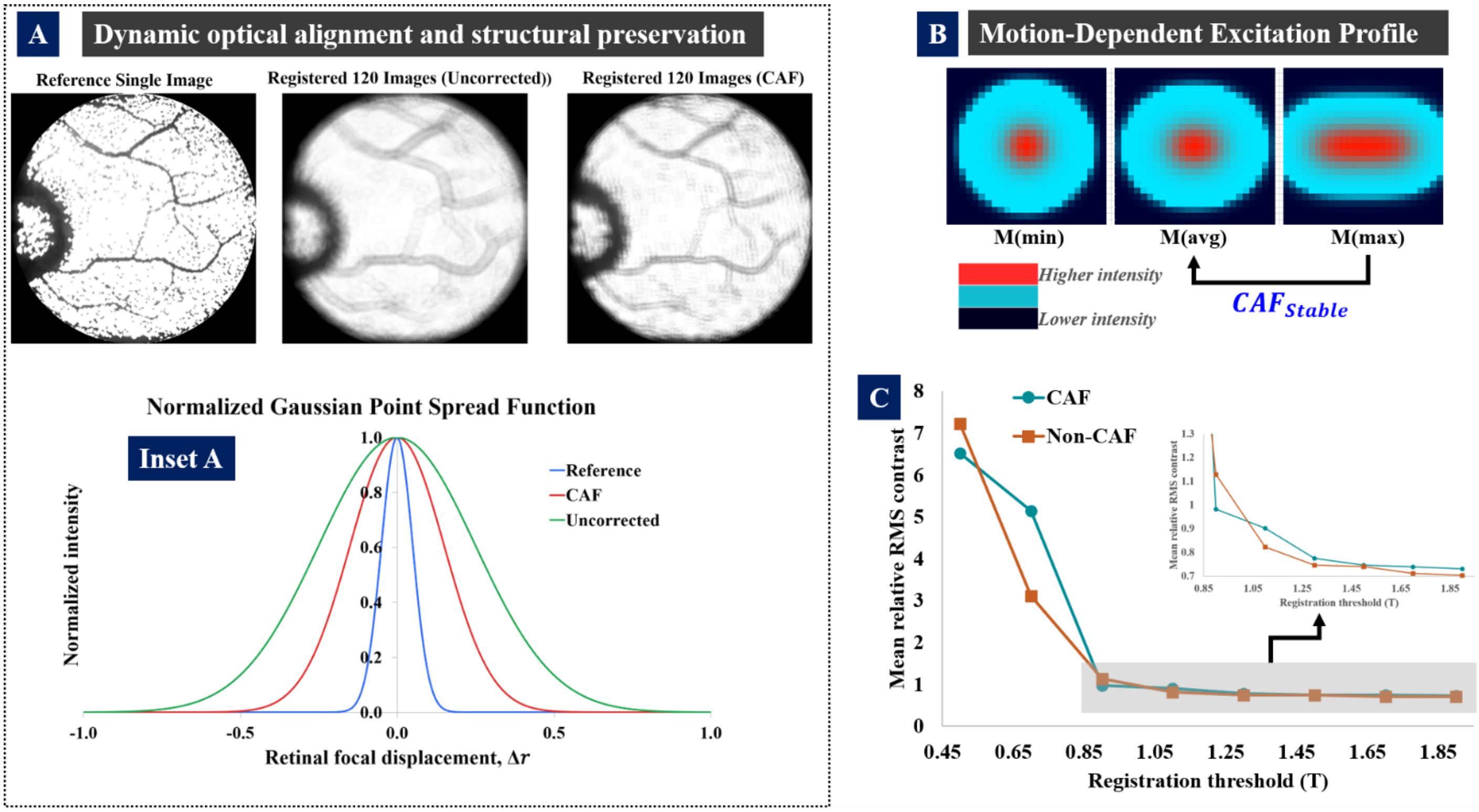

***Fig. 6 Dynamic optical alignment and structural preservation during in-vivo retinal imaging A*** *Representative single-frame retinal reference image and 120-frame reconstructions obtained with registration alone and with CAF-guided alignment, shown from left to right. The inset shows the corresponding normalized Gaussian point-spread profiles as a function of retinal focal displacement* ($\Delta r$). ***B*** *Simulated excitation profiles from for minimum* ($M_{min}$), *average* ($M_{avg}$)*and maximum* ($M_{max}$) *retinal motion, shown from left to right. The excitation profile elongates as motion increases.* ***C*** *Mean relative root-mean-square (RMS) contrast of registered two-photon excited fluorescence (2PEF) reconstructions as a function of registration threshold (T) for the four subjects in Fig. 5 (S3–S6). Each point is the four-subject mean for CAF or non-CAF acquisition. The inset enlarges the shaded region (T=0.9–1.9).*

**Fig. 6B** shows simulated excitation profiles at minimum, average, and maximum retinal motion. As motion increases, the profile broadens laterally, indicating reduced excitation confinement. This provides a physical rationale for CAF-guided alignment, which estimates beam–eye alignment and adjusts the refractive-lens position during acquisition to maintain focal confinement as the eye moves.

Fig. 6C shows how frame selection affected the contrast of the 2PEF reconstructions in Fig. 5. Relative root-mean-square (RMS) contrast was calculated as the spatial standard deviation of fluorescence intensity divided by its mean within the same image region. Increasing the registration threshold (T) admitted frames with greater residual SLO mismatch. Across the four paired subjects, increasing (T) from 0.5 to 0.7 reduced mean contrast by 21% with CAF (6.52 to 5.14) and by 57% without CAF (7.24 to 3.11). The curves approached one another at (T=0.9), and mean contrast was slightly higher with CAF at each subsequent threshold (T=1.1–1.9).

The smaller initial contrast loss shows that CAF-guided reconstructions retained more of their contrast when the frame-selection criterion was first relaxed. This finding complements the clearer delineation of retinal features in Fig. 5 and supports the use of CAF-guided alignment during *in vivo* human two-photon imaging. Evaluation in eyes with retinal disease and integration with higher-bandwidth adaptive optics remain future directions.

The proposed CAF integrates excitation confinement, effective excitation density, and beam to eye coupling to quantify optical alignment frame by frame during *in vivo* retinal two-photon imaging. It guides alignment during acquisition and complements adaptive optics and image registration. Modeling and observations in healthy subjects support the role of stable alignment in preserving retinal detail despite variable fluorescence intensity, providing a basis for longitudinal studies of retinal disease.

# Method

**Study Design:** This study evaluated dynamic optical alignment during in vivo human retinal 2PO in ten healthy adults. During manually aligned acquisitions, the visibility of retinal structures in 2PEF images varied across sessions, motivating the development of CAF-guided alignment. Seven participants contributed 108 registered retinal measurements obtained during conventional imaging across a range of beam–eye coupling conditions and physiological motion states. These measurements were used to establish the empirical response function and cumulative distribution function describing excitation confinement, providing an empirical basis for the CAF framework. Five participants underwent CAF-guided imaging, of whom four (Subjects 3–6) were included in the paired CAF and non-CAF comparisons. Subjects 1 and 6 participated in both the empirical characterization and CAF evaluation cohorts, yielding ten unique participants overall. The framework combined a physics-based formulation with empirically characterized responses. Repeated acquisitions were performed under fixed laser, detector and scan settings, and synchronized SLO and 2PEF images were processed using the same registration pipeline. The study was descriptive and focused on methodological evaluation rather than clinical group comparisons. Repeated acquisitions were performed under fixed laser, detector and scan settings so that changes in the paired SLO reflectance and 2PEF signals could be attributed primarily to optical alignment and ocular motion. The numbering is different in paper than stored data sets, numbering in this manuscript was design with the date of availability sequence. The prespecified outputs were the registered SLO and 2PEF intensities, lateral displacement, motion-dependent confinement term f(M), local fluctuation term g(M), frame-wise CAF, stability index S, measured Area of Scanning ($AOS_{live}$), CAF-predicted AOS ($AOS_{predicted}$). The study was descriptive and was not powered for a clinical group comparison. No randomization or investigator blinding was used because each participant served as the reference for repeated optical-alignment measurements. All synchronized image pairs for which both detector channels were available were processed with the same pipeline. Frames that did not satisfy the prespecified registration-quality criteria were retained for traceability but were not used to update CAF or issue lens-control commands.

**Human participants and ethical approval**[28-31]

Human participants and ethical approval. Human retinal imaging was performed at the Gavin Herbert Eye Institute, University of California, Irvine, under protocol HS20195254, approved by the University of California, Irvine Institutional Review Board. All procedures were conducted in accordance with the Declaration of Helsinki, and written informed consent was obtained from each participant before imaging. The approved protocol permitted the enrollment of adults aged 18–95 years. The study cohort comprised ten healthy adults aged 20–45 years (mean ± s.d., 28.2 ± 6.9 years), including one female and nine male participants. The left eye of each participant was imaged non-mydriatically, without pharmacological pupil dilation except subject-6. Eligibility criteria included a healthy imaged eye, normal visual acuity, sufficiently clear ocular media and stable fixation during image acquisition. Eyes with any ocular diagnosis other than refractive error were excluded. Experimental images were not used for clinical diagnosis.

**Two-photon ophthalmoscope:** A custom-built 2PO system was used for simultaneous near-infrared reflectance and 2PEF imaging (Fig. 1A). Excitation was provided by a mode-locked SHG780/ML101 femtosecond source operated at a central wavelength of 770nm, pulse duration of 75 fs and a repetition rate of 5.6 MHz. The average power at the corneal plane was 300 µW for the measurements reported here. The source beam diameter of 2.5 mm was expanded to 3.0-3.5 mm at the cornea to accommodate subject-specific ocular optics and pupil positioning.

The excitation path contained a beam expander (BE), gradient filters (GF) for continuous power adjustment, a beam splitter, a galvanometer scanner and a subject-specific refractive correction lens ($L_2$). Dichroic separation permitted simultaneous collection of the reflected near-infrared signal and visible 2PEF. SLO reflectance was detected with an avalanche photodiode (APD130A/M, Thorlabs), and fluorescence was detected with a photomultiplier tube (H7422, Hamamatsu Photonics). The detector streams shared the same scan timing, and the transformation estimated from the higher-signal SLO channel was applied without modification to the paired 2PEF frame.

**Dispersion compensation and spectral assessment:** Group-delay dispersion introduced by the excitation optical path was precompensated using an adjustable prism-pair compressor [1,2]. Following optical alignment, a two-plate assembly was temporarily introduced during bench calibration to assess the spectral response of the aligned optical path to controlled changes in plate angle. Excitation spectra were recorded at the laser output and nominal eye plane for a series of angular settings, including a zero-angle reference. At each measurement position, the change in spectral full width at half maximum (FWHM) relative to the zero-angle setting was calculated. These changes were compared at corresponding plate angles to test whether

$$[\Delta\lambda_{\mathrm{FWHM}}(0) - \Delta\lambda_{\mathrm{FWHM}}(\phi)]_{\mathrm{source(near\ half\ waveplate)}} \approx [\Delta\lambda_{\mathrm{FWHM}}(0) - \Delta\lambda_{\mathrm{FWHM}}(\phi)]_{\mathrm{eye}} \tag{M1}$$

within measurement uncertainty, where $\phi$ denotes the plate-angle setting and $\Delta\lambda_{\mathrm{FWHM}}$ is the measured spectral bandwidth. This comparison provided a spectral consistency check across the tested angular settings. Assessment of sensitivity to subject movement additionally requires measurements of beam position, pupil overlap, and reflectance and fluorescence collection. The two-plate assembly was removed before in vivo imaging.

**Scanning geometry and image acquisition:** The galvanometer generated 256 × 256 pixel images over a nominal 28° retinal field. The pixel dwell time was approximately 19.5 µs (+0.5 µs flyback) and the frame period was approximately 1.312 s. Each synchronized run contained 30 paired SLO and 2PEF frames. Maximum four sequential runs, separated by 10-min intervals, runs yielded approximately 120 SLO and 2PEF image pairs per measurement condition. Acquisition followed the synchronized targeting, alignment and registration (STAR) protocol described previously[26]. The geometrically accessible scanning area was defined from the scan angles and the refractive-lens geometry. If d is the distance from the scanning plane to $L_2$, f is the focal length of $L_2$, and $\theta_x$ and $\theta_y$ are the full horizontal and vertical scan angles, respectively[32], then

$$\mathrm{AOS}_{\mathrm{geo}} = 4(d - f)^2 \tan(\theta_x/2)\tan(\theta_y/2) \tag{M2}$$

This model estimates the optical field made accessible by the scanner and refractive correction lens. It was used to establish the allowable geometric operating range.

**Ocular light-exposure assessment:** Ocular exposure was evaluated for the wavelength, pulse duration, repetition rate, corneal beam diameter, average corneal power, scan field, dwell time, frame period and number of frames using the ophthalmic-device framework described by Delori et al[25]. The pulse energy at 300 µW and 5.6 MHz was approximately 53.6 pJ. A 19.5 µs pixel dwell contained approximately 109 pulses. For a 30-frame run, the cumulative local beam-on time at a repeatedly addressed retinal location was 585 µs. Both the single-dwell and repeated-pulse limits were evaluated, and all measurements remained below the governing maximum permissible exposure. The 3.0-3.5 mm corneal beam diameter and scanned-field geometry used in the experiment were included in the exposure calculation.

Ocular exposure was assessed using the implemented ANSI Z136.1-2022[33] framework and the ophthalmic-device formulation of Delori et al[25]. The calculation used a wavelength of 770 nm, pulse duration of 75 fs, repetition rate of 5.6 MHz, corneal beam diameter of 3.2889 mm and applied corneal power of 300 µW. Imaging comprised 256 × 256-pixel frames over a 25° × 25° field, with a pixel dwell time of 19.5 µs and frame period of 1.278 s. For a 30-frame run, the cumulative local scanning exposure and full-duration stationary exposure were

$$t_{\mathrm{scan}} = 30 \times 19.5\ \mu\mathrm{s} = 585\ \mu\mathrm{s},\ T = 30 \times 1.278\ \mathrm{s} = 38.34\ \mathrm{s}.$$

At 300 µW, the pulse energy was $P/f_{\mathrm{rep}} = 53.6\mathrm{pJ}$, corresponding to approximately 109 pulses per pixel dwell.

The logged scanning calculation yielded permissible corneal powers of 20.50 mW and 6.151 mW under the ANSI and Delori implementations, respectively. However, the stationary-beam condition was adopted as the more conservative comparison, assuming that illumination remained at one retinal location throughout the 38.34-s run, without crediting exposure redistribution by scanning. This approach is consistent with Delori et al.’s recommendation to assess the static-beam condition first.

For the stationary calculation, the small-source correction was unity, and the wavelength correction was $C_A = C_T = 10^{0.002(770-700)} = 1.3804$. The implemented ANSI expression used the 7-mm limiting-aperture area, $A_7 = 0.384845 \text{ cm}^2$, and thermal breakpoint $T_2 = 10$s:

$$P_{\text{ANSI}} = A_7(1.8 \times 10^{-3} \text{ W cm}^{-2})C_A \left(\frac{T_2}{1 \text{ s}}\right)^{-1/4} = 537.72 \, \mu\text{W}$$

The Delori ophthalmic formulation retained the full exposure-duration dependence. With the small-source and near-infrared pupil factors both equal to unity, the corresponding limit was

$$P_{\text{Delori}} = (0.693 \text{ mW})C_T \left(\frac{T}{1 \text{ s}}\right)^{-1/4} = 0.693(1.3804)(38.34)^{-1/4} \text{ mW} = 384.43 \, \mu\text{W}.$$

These calculations reproduce the stationary-beam limits recorded in the audit. The lower limit was used for comparison with the applied power:

$$P_{\text{limit}} = \min(537.72, 384.43) = 384.43 \, \mu\text{W}, \; R = \frac{P_{\text{applied}}}{P_{\text{limit}}} = \frac{300}{384.43} = 0.780 < 1.$$

Thus, the applied corneal power of 300 µW was approximately 22% below the governing calculated stationary-beam thermal limit for the evaluated 30-frame acquisition, without relying on scanning to reduce local exposure.

**Derivation of the excitation-confinement parameter:** Two-photon excited fluorescence depends quadratically on local excitation intensity under nonsaturating conditions, producing preferential excitation near the focal region where photon density is greatest[1,3]. This nonlinear dependence provides the physical motivation for characterizing the spatial extent of the fluorescence response[4]. Spatially defined excitation-confinement measures have previously been constructed by comparing excitation within a selected focal region with the total excitation distribution, using squared intensity for two-photon excitation[34].

The present construction characterizes the relative spatial extent of the measured SLO and 2PEF profiles using their full widths at half maximum and integrated profile areas. FWHM-based characterization has also been used to assess optical resolution in retinal two-photon microscopy[4]. Here, however, FWHM describes the measured scan profile and is not assumed to be a direct measurement of the focal point-spread function[35].

Let $I_j(r)$ denote a nonnegative spatial intensity profile for channel $j \in \{\text{SLO}, \text{2PEF}\}$, evaluated over the same retinal coordinate interval $\Omega$. For the assumed unit-peak normalization,

$$p_j(r) = \frac{I_j(r)}{\max_{r \in \Omega} I_j(r)},$$

with a nonzero profile maximum. This normalization removes a uniform multiplicative amplitude factor while retaining the relative spatial distribution.

The profile width is defined as

$$W_j \equiv \text{FWHM}_j = r_{j,+} - r_{j,-},$$

where the two half-maximum crossings surrounding the principal peak satisfy

$$p_j(r_{j,-}) = p_j(r_{j,+}) = \frac{1}{2}$$

The corresponding area under the normalized profile is

$$A_j = \int_{\Omega} p_j(r) \, \mathrm{d}r$$

For uniformly sampled data, this can be approximated by

$$A_j \approx \sum_{r_k \in \Omega} p_j(r_k) \, \Delta r,$$

where $\Delta r$ is the spatial sampling interval. Because $p_j(r)$ is dimensionless, $A_j$ has units of the sampled coordinate and represents an intensity-weighted spatial extent rather than a two-dimensional retinal surface area.

The fluorescence profile is then referenced to the simultaneously acquired reflectance profile through two dimensionless ratios:

$$r_W = \frac{W_{\mathrm{2PEF}}}{W_{\mathrm{SLO}}} = \frac{\mathrm{FWHM}_{\mathrm{2PEF}}}{\mathrm{FWHM}_{\mathrm{SLO}}},$$

and

$$r_A = \frac{A_{\mathrm{2PEF}}}{A_{\mathrm{SLO}}}$$

The width ratio $r_W$ describes the relative central profile extent, whereas $r_A$ incorporates the complete normalized profile, including contributions outside the half-maximum region.

Axiomatic approaches to combining ratios specify the desired properties of an aggregation function, such as separability, consensus and homogeneity.[5] The following derivation applies this general approach to the two profile descriptors; the particular conditions and their optical application are specified here rather than taken directly from that reference[36].

For positive $r_W$ and $r_A$, consider the multiplicative power-law family

$$\mathcal{C}(r_W, r_A) = K\, r_W^a r_A^b,$$

where $K$ is a normalization constant and $a$ and $b$ determine the relative contributions of the width and area ratios. When both descriptors equal their reflectance references, the composite index should equal unity:

$$\mathcal{C}(1,1) = 1.$$

Substitution gives

$$K = 1.$$

Neither descriptor is assigned greater weight, so the aggregation is required to be symmetric under interchange:

$$\mathcal{C}(r_W, r_A) = \mathcal{C}(r_A, r_W).$$

Therefore,

$$r_W^a r_A^b = r_A^a r_W^b.$$

For arbitrary positive ratios, this requires

$$a = b.$$

When both descriptors have the same relative value $t > 0$, their combination should reproduce that value:

$$\mathcal{C}(t,t) = t.$$

Consequently,

$$t^{a+b} = t$$

for every positive $t$, giving

$$a + b = 1.$$

Combining these conditions yields

$$a = b = \frac{1}{2}.$$

Thus, within the specified multiplicative power-law family, the excitation-confinement parameter becomes

$$C_{\mathrm{AOS}} = \sqrt{\left(\frac{\mathrm{FWHM}_{\mathrm{2PEF}}}{\mathrm{FWHM}_{\mathrm{SLO}}}\right)\left(\frac{A_{\mathrm{2PEF}}}{A_{\mathrm{SLO}}}\right)} \tag{M4}$$

This is the equal-weight geometric mean of the two dimensionless descriptors. Equivalently,

$$\ln C_{\mathrm{AOS}} = \frac{1}{2}\ln r_W + \frac{1}{2}\ln r_A.$$

The logarithmic form makes the weighting explicit: proportional changes in either ratio contribute equally to the composite index. The square root also preserves a common relative change. When $r_W = r_A = t$,

$$C_{\mathrm{AOS}} = \sqrt{t^2} = t,$$

rather than the squared value $t^2$. The exponent ½ therefore follows from the stated aggregation conditions, not from the quadratic dependence of two-photon fluorescence on excitation intensity. Under these definitions, $C_{\mathrm{AOS}}$ is a dimensionless composite measure of relative profile width and integrated spatial extent. It does not directly measure excitation volume, because neither input provides an independent axial dimension. Its construction also does not require the two descriptors to be statistically independent.

Matching descriptors, $r_W = r_A = 1$, give $C_{\mathrm{AOS}} = 1$. However, the converse is not guaranteed: different ratios can also have a product of unity. Likewise, a decrease in the index requires a decrease in the product $r_W r_A$; it does not follow from fluorescence-profile broadening alone.

For comparisons with the selected stable optical state, the manuscript’s reference normalization is retained:

$$C_N(M) = \frac{C_{\mathrm{AOS}}(M)}{C_{\mathrm{AOS}}^{\mathrm{stable}}}, \tag{M5}$$

where $M$ denotes the motion variable and $C_{\mathrm{AOS}}^{\mathrm{stable}} > 0$is the value obtained for the designated stable reference. This normalization assigns unity to that reference without requiring its underlying SLO and 2PEF profiles to have identical widths or integrated areas.

### R2LP + CAF integration for in vivo imaging

A custom Python/Tkinter graphical user interface (GUI) integrated paired SLO and 2PEF image processing, fluorescence-guided initial lens positioning (R2LP) and CAF-based refractive-lens control. Exported detector frames were independently min–max scaled to eight-bit grayscale and paired by frame index. This scaling does not preserve absolute detector amplitudes. An affine transformation was estimated from contrast-enhanced SLO images using enhanced correlation coefficient (ECC) registration, with phase-correlation translation as a fallback. The same transformation was applied to the corresponding 2PEF frame, maintaining a common spatial transformation across both channels.

When enabled, R2LP established the initial lens-position reference through a bounded axial sweep. The software defaults specified a 0–10 mm travel range, with termination after 30 accepted frames or 40 s, whichever occurred first. The reference position was selected from the frame with maximum mean unregistered fluorescence intensity; the preceding sampled position was selected instead when its separation from that position was no greater than 2 mm. Following sweep termination, pending motion requests were cleared, and a 10-s waiting interval preceded movement to the selected position. A 5-s settling interval and a further 5-s position-verification interval followed, with one corrective request permitted for deviations exceeding 0.5 mm. CAF processing remained suspended during this initialization sequence.

During CAF operation, paired registered-image means and motion-dependent terms were used to update CAF frame by frame. The live Area of Scanning (AOS) estimate was calculated as the above-threshold pixel fraction within a centered circular mask in the cumulative mean registered fluorescence image, refreshed every ten accepted frames by default. The mean and temporal variability of accumulated finite CAF values provided a bounded AOS prediction, which was combined with the live AOS estimate and optical geometry to calculate candidate axial corrections. With automatic control enabled, eligible corrections were accumulated into non-overlapping blocks of ten registered-frame samples by default. The median correction generated at most one motor command per completed block, subject to a 0.1-mm minimum correction, stage-travel bounds and a configurable reference-offset limit. Commands were transmitted through the Thorlabs Kinesis K-Cube stepper interface. Thus, optical assessment was frame-resolved, whereas mechanical feedback was applied blockwise. CAF histories, AOS estimates, lens positions and command-associated frame records were saved for subsequent analysis.

### Use of AI-assisted tools

The authors used ChatGPT (OpenAI) for language editing, manuscript formatting, software documentation and minor software interface and metadata updates, and Paperpal for manuscript formatting. No human participant data were shared with these AI tools. The authors reviewed all AI-assisted content and changes and take full responsibility for the final work.

## Data availability

The data supporting the findings of this study are included in the manuscript and Supplementary Information. Additional data are available from the corresponding authors upon reasonable request, subject to restrictions protecting the confidentiality of human participants.

## Code availability

The CAF retinal imaging and retinal displacement analysis code is publicly available at https://github.com/atuldubey1200/CAF-Retinal-Imaging under the MIT License.

## Acknowledgements

The authors thank Dr. Grazyna Palczewska for her valuable assistance and support.

## Funding

This work was supported by the National Eye Institute of the National Institutes of Health (NIH) under Career Development Award K08EY034912 (AWB) and training grant T32EY032448 (FA); the National Science Foundation (NSF) Graduate Research Fellowship Program under Grant No. DGE-1839285 (FA); a BrightFocus Foundation Early Investigator Award in Macular Degeneration Research (M2021013N, AWB); and the Arnold and Mabel Beckman Foundation (to the University of California, Irvine Department of Ophthalmology; AKD). The authors also acknowledge an unrestricted grant from Research to Prevent Blindness to the Gavin Herbert Eye Institute at the University of California, Irvine. The authors acknowledge an unrestricted grant from Research to Prevent Blindness to the Gavin Herbert Eye Institute at the University of California, Irvine.The content is solely the responsibility of the authors and does not necessarily represent the official views of the NIH. Any opinions, findings, and conclusions or recommendations expressed in this material are those of the authors and do not necessarily reflect the views of the NSF.

## Author contributions

Conceptualization, methodology, CAF model development, optical engineering, two-photon ophthalmoscope alignment, software development and automation: A.K.D.; human participant testing and pre- and post-exposure ocular structure and function assessments, including microperimetry, OCT, fundus imaging, visual acuity and visual-function questionnaires: R.F.L.A.; data processing and visualization: A.K.D.; data analysis, manuscript design and writing: A.K.D. and A.W.B.; manuscript editing: A.K.D., R.F.L.A. and A.W.B. A.W.B. provided guidance on translating the CAF model into an automated workflow. A.K.D. and R.F.L.A. contributed equally to the experimental work in their respective roles described above.

## Corresponding authors

Correspondence and requests for materials should be addressed to Atul Kumar Dubey (atulkumd@hs.uci.edu) or Andrew W. Browne (abrowne1@hs.uci.edu).

## Conflict of Interest

The authors declare no competing interests.

# References

1. Palczewska, G. *et al.* Noninvasive two-photon microscopy imaging of mouse retina and retinal pigment epithelium through the pupil of the eye. *Nat. Med.* **20**, 785–789 (2014). https://doi.org/10.1038/nm.3590
2. Hunter, J. J., Masella, B., Dubra, A., Sharma, R., Yin, L., Merigan, W. H., Palczewska, G., Palczewski, K. & Williams, D. R. Images of photoreceptors in living primate eyes using adaptive optics two-photon ophthalmoscopy. *Biomed. Opt. Express* **2**, 139–148 (2011). https://doi.org/10.1364/BOE.2.000139
3. Sharma, R., Williams, D. R., Palczewska, G., Palczewski, K. & Hunter, J. J. Two-photon autofluorescence imaging reveals cellular structures throughout the retina of the living primate eye. *Invest. Ophthalmol. Vis. Sci.* **57**, 632–646 (2016). https://doi.org/10.1167/iovs.15-17961
4. Denk, W., Strickler, J. H. & Webb, W. W. Two-photon laser scanning fluorescence microscopy. *Science* **248**, 73–76 (1990). DOI:10.1126/science.2321027
5. Xu, C., Zipfel, W., Shear, J. B., Williams, R. M. & Webb, W. W. Multiphoton fluorescence excitation: new spectral windows for biological nonlinear microscopy. *Proc. Natl. Acad. Sci. U.S.A.* **93**, 10763–10768 (1996). https://doi.org/10.1073/pnas.93.20.10763
6. Schwarz, C. *et al.* Safety assessment in macaques of light exposures for functional two-photon ophthalmoscopy in humans. *Biomed. Opt. Express* **7**, 5148–5169 (2016). https://doi.org/10.1364/BOE.7.005148
7. Boguslawski, J. *et al.* In vivo imaging of the human eye using a 2-photon-excited fluorescence scanning laser ophthalmoscope. *J. Clin. Invest.* **132**, e154218 (2022). https://doi.org/10.1172/JCI154218
8. Imanishi, Y. *et al.* Noninvasive two-photon imaging reveals retinyl ester storage structures in the eye. *J. Cell Biol.* **164**, 373–383 (2004). https://doi.org/10.1083/jcb.200311079
9. Redmond, T.M. *et al.* Rpe65 is necessary for production of 11-cis-vitamin A in the retinal visual cycle. *Nat. Genet.* **20**, 344–351 (1998).(Redmond et al., 1998). https://doi.org/10.1038/3813

10. Liu, J., Itagaki, Y., Ben-Shabat, S., Nakanishi, K. & Sparrow, J.R. The biosynthesis of A2E, a fluorophore of aging retina, involves the formation of the precursor, A2-PE, in the photoreceptor outer segment membrane. *J. Biol. Chem.* **275**, 29354–29360 (2000). https://doi.org/10.1074/jbc.m910191199
11. Delori, F.C., Dorey, C.K., Staurenghi, G., Goger, D.G. & Weiter, J.J. In vivo fluorescence of the ocular fundus exhibits retinal pigment epithelium lipofuscin characteristics. *Invest. Ophthalmol. Vis. Sci.* **36**, 718–729 (1995). https://pubmed.ncbi.nlm.nih.gov/7890502/
12. Sparrow, J.R., Gregory-Roberts, E., Yamamoto, K., Blonska, A., Ghosh, S.K., Ueda, K. & Zhou, J. The bisretinoids of retinal pigment epithelium. *Prog. Retin. Eye Res.* **31**, 121–135 (2012). https://doi.org/10.1016/j.preteyeres.2011.12.001
13. Palczewska, G. *et al.* Noninvasive multiphoton fluorescence microscopy resolves retinol and retinal condensation products in mouse eyes. *Nat. Med.* **16**, 1444–1450 (2010). https://doi.org/10.1038/nm.2260
14. Palczewska, G., Golczak, M., Williams, D. R., Hunter, J. J. & Palczewski, K. Endogenous fluorophores enable two-photon imaging of the primate eye. *Invest. Ophthalmol. Vis. Sci.* **55**, 4438–4447 (2014). https://doi.org/10.1167/iovs.14-14395
15. Sharma, R., Schwarz, C., Palczewska, G., Palczewski, K., Williams, D. R. & Hunter, J. J. In vivo two-photon fluorescence kinetics of primate rods and cones. *Invest. Ophthalmol. Vis. Sci.* **57**, 647–657 (2016). https://doi.org/10.1167/iovs.15-17946
16. Sharma, R., Schwarz, C., Hunter, J. J., Palczewska, G., Palczewski, K. & Williams, D. R. Formation and clearance of all-trans-retinol in rods investigated in the living primate eye with two-photon ophthalmoscopy. *Invest. Ophthalmol. Vis. Sci.* **58**, 604–613 (2017). https://doi.org/10.1167/iovs.16-20061
17. Jarosz, J. *et al.* High temporal resolution aberrometry in a 50-eye population and implications for adaptive optics error budget. *Biomed. Opt. Express* **8**, 2088–2105 (2017). https://doi.org/10.1364/BOE.8.002088
18. Wahl, D. J., Ju, M. J., Jian, Y. & Sarunic, M. V. Non-invasive cellular-resolution retinal imaging with two-photon excited fluorescence. *Biomed. Opt. Express* **10**, 4859–4873 (2019). https://doi.org/10.1364/BOE.10.004859
19. Moon, B. *et al.* Alignment, calibration, and validation of an adaptive optics scanning laser ophthalmoscope for high-resolution human foveal imaging. *Appl. Opt.* **63**, 730–742 (2024). https://doi.org/10.1364/AO.504283
20. Guirao, A., Williams, D. R. & Cox, I. G. Effect of rotation and translation on the expected benefit of an ideal method to correct the eye’s higher-order aberrations. *J. Opt. Soc. Am. A* **18**, 1003–1015 (2001). https://doi.org/10.1364/JOSAA.18.001003
21. Sheehy, C. K., Tiruveedhula, P., Sabesan, R. & Roorda, A. Active eye-tracking for an adaptive optics scanning laser ophthalmoscope. *Biomed. Opt. Express* **6**, 2412–2423 (2015). https://doi.org/10.1364/BOE.6.002412
22. Dubey, A. K., Aguas, R. F. L. & Browne, A. W. Fluorescence Structural Overlap and Depth Fidelity Loss from Physiological Eye Motion during Human In-Vivo Two Photon Retinal Imaging. In *Optica Biophotonics Congress 2026, Technical Digest Series* (Optica Publishing Group, 2026), paper TT2E.5. https://doi.org/10.1364/TRANSLATIONAL.2026.TT2E.5
23. Cooper, R. F. *et al.* Effects of intraframe distortion on measures of cone mosaic geometry from adaptive optics scanning light ophthalmoscopy. *Transl. Vis. Sci. Technol.* **5**, 10 (2016). https://doi.org/10.1167/tvst.5.1.10
24. Liang, J. & Williams, D. R. Aberrations and retinal image quality of the normal human eye. *J. Opt. Soc. Am. A* **14**, 2873–2883 (1997). https://doi.org/10.1364/JOSAA.14.002873
25. Delori, F. C., Webb, R. H. & Sliney, D. H. Maximum permissible exposures for ocular safety (ANSI 2000), with emphasis on ophthalmic devices. *J. Opt. Soc. Am. A* **24**, 1250–1265 (2007). https://doi.org/10.1364/JOSAA.24.001250
26. Boguslawski, J. et al. In vivo imaging of the human retina using a two-photon excited fluorescence ophthalmoscope. STAR Protoc. 4, 102225 (2023). https://doi.org/10.1016/j.xpro.2023.102225
27. Lakowicz, J. R. *Principles of Fluorescence Spectroscopy*. 3rd edn (Springer, 2006) (Sections 1.11.1, 18.1–18.3 and 18.8, pp. 19–21, 607–610 and 616–619). https://doi.org/10.1007/978-0-387-46312-4
28. World Medical Association. World Medical Association Declaration of Helsinki: Ethical principles for medical research involving human subjects. *JAMA* **310**, 2191–2194 (2013). https://doi.org/10.1001/jama.2013.281053
29. World Medical Association. World Medical Association Declaration of Helsinki: Ethical principles for medical research involving human participants. *JAMA* **333**, 71–74 (2025). https://doi.org/10.1001/jama.2024.21972
30. Liu, T. *et al.* Noninvasive near infrared autofluorescence imaging of retinal pigment epithelial cells in the human retina using adaptive optics. *Biomed. Opt. Express* **8**, 4348–4360 (2017). https://doi.org/10.1364/BOE.8.004348
31. Liu, S. L. *et al.* A randomised trial of non-mydriatic ultra-wide field retinal imaging versus usual care to screen for diabetic eye disease: rationale and protocol for the Clearsight trial. *BMJ Open* **7**, e015382 (2017). https://doi.org/10.1136/bmjopen-2016-015382

32. Pineau Noël, V., Masoumi, S., Parham, E. et al. Tools and tutorial on practical ray tracing for microscopy. *Neurophotonics* **8**, 010801 (2021). https://doi.org/10.1117/1.NPh.8.1.010801
33. American National Standards Institute. *American National Standard for Safe Use of Lasers*. ANSI Z136.1-2022 (Laser Institute of America, 2022). https://webstore.ansi.org/standards/lia/ANSIZ1362022
34. Welf, E.S. *et al.* Quantitative multiscale cell imaging in controlled 3D microenvironments. *Dev. Cell* **36**, 462–475 (2016). https://doi.org/10.1016/j.devcel.2016.01.022
35. Qin, Z. *et al.* Adaptive optics two-photon microscopy enables near-diffraction-limited and functional retinal imaging in vivo. *Light Sci. Appl.* **9**, 79 (2020).
36. Aczél, J. & Saaty, T. L. Procedures for synthesizing ratio judgements. *J. Math. Psychol.* **27**, 93–102 (1983). https://doi.org/10.1016/0022-2496(83)90028-7.